\documentclass[11pt,a4paper]{article}
\usepackage[left=28mm,right=28mm,top=26mm,bottom=26mm,headheight=14pt,headsep=16pt,footskip=28pt]{geometry}
\usepackage{amsmath,amsfonts,amsthm}
\usepackage[T1]{fontenc}
\usepackage{lmodern}
\usepackage{booktabs,xcolor}
\usepackage{hyperref}
\definecolor{ink}{HTML}{162F44}
\definecolor{link}{HTML}{075A72}
\hypersetup{colorlinks=true,linkcolor=link,citecolor=link,urlcolor=link,
 pdftitle={Tight Bounds for Grid-Regular Decompositions of Matrices and Matrix Products},
 pdfauthor={Xin Shen},pdfsubject={Grid regularity and the number of pieces in matrix decompositions},
 pdfkeywords={grid norms, matrix decompositions, incidence bounds, Boolean matrix multiplication}}
\makeatletter
\def\ps@gridpaper{%
 \def\@oddhead{\footnotesize\color{ink}Grid-regular decompositions of matrices and matrix products\hfil Xin Shen}%
 \let\@evenhead\@oddhead
 \def\@oddfoot{\hfil\small\thepage\hfil}\let\@evenfoot\@oddfoot}
\makeatother
\newtheorem{theorem}{Theorem}
\newtheorem{lemma}[theorem]{Lemma}
\newtheorem{proposition}[theorem]{Proposition}
\newtheorem{corollary}[theorem]{Corollary}
\theoremstyle{definition}

\newcommand{\eps}{\varepsilon}
\newcommand{\E}{\mathbb E}
\newcommand{\F}{\mathbb F}
\newcommand{\N}{\mathbb N}

\newcommand{\one}{\mathbf{1}}
\newcommand{\trans}{\top}
\newcommand{\den}{\operatorname{dens}}
\newcommand{\nnz}{\operatorname{nnz}}

\newcommand{\clw}{CLW}
\newcommand{\afk}{AFKLM}
\newcommand{\Kt}{K_{\mathrm{2}}}
\newcommand{\Kp}{K_{\mathrm{path}}}
\newcommand{\Kw}{K_{\mathrm{mass}}}
\newcommand{\Ki}{K_{\mathrm{int}}}
\newcommand{\cost}{\Phi}

\newcommand{\ceil}[1]{\lceil#1\rceil}
\newcommand{\floor}[1]{\lfloor#1\rfloor}

\newcommand{\arxiv}[1]{\href{https://arxiv.org/abs/#1}{arXiv:#1}}
\newcommand{\clwsource}[2]{\href{https://github.com/lockqueue/bmm/blob/5ed66a2c9a39ff7f1dd27dd4d2be476a83757fd8/paper.tex\#L#1-L#2}{source lines #1--#2}}
\title{Tight Bounds for Grid-Regular Decompositions\\[3pt]
of Matrices and Matrix Products}
\author{Xin Shen}
\date{December 2026}
\newcommand{\gridaffiliation}{Shandong University, Jinan, Shandong, China}
\newcommand{\gridemail}{\href{mailto:2390299835@qq.com}{\texttt{2390299835@qq.com}}}
\makeatletter
\renewcommand{\maketitle}{%
  \thispagestyle{plain}
  \begin{center}
  {\color{ink}\LARGE\bfseries\@title\par}
  \vspace{7pt}
  {\large\@author\par}
  \vspace{3pt}
  {\small\gridaffiliation\par}
  {\small\gridemail\par}
  \vspace{3pt}
  {\small\@date\par}
  \end{center}}
\makeatother
\begin{document}
\maketitle

\begin{abstract}
Grid regularity decompositions separate a binary matrix, or a pair of binary
matrices, into sparse and regular pieces.
How many pieces are necessary if the decomposition may be chosen arbitrarily? We
determine the base-two logarithm of the worst-case minimum list length up to
constant factors, for error $1/160$ and even grid order $d\ge 640$.
For one matrix, with sparsity threshold $2^{-t}$ and total area at most $t+2$
times the input area, the answer is $\Theta(dt)$ for $8\le t\le d$.
For products, we fix the grid order and the sparsity threshold $2^{-d}$ and vary
the multiplier $\Lambda\ge 128$ in the density-weighted volume bound of Cui, Liu
and Woodruff.
The answer is $\Theta(d(1+\max\{0,d-2\log_2\Lambda\}))$.
Thus even an exponential increase in the budget can leave the exponent quadratic.
The product lower bound applies to every admissible list whose total
path count is at least that of the input. Pieces may overlap, delete
edges and count some paths repeatedly while omitting others. We bound
their capacity using finite-field incidences. The matching upper bound
partitions the paths by grouping middle vertices at a density threshold
that depends on the remaining recursion depth.
We also quantify the effects of input size and a direct budget on sparse scans.
\end{abstract}

\section{Introduction}\label{sec:intro}
The integer product of two binary matrices counts paths $x\to y\to z$
in a tripartite graph. Grid regularity decompositions group these paths
into smaller instances. Sparse instances admit direct scans. The others
must pass regularity tests on both sides of the middle layer.

How few pieces suffice under a bound on their total weighted volume?
A piece per middle vertex suffices. Can we bound the number of pieces
independently of the input size? For each
input we minimize over lists that meet the budget and the required
path count. Pieces may overlap and may delete arbitrary input edges.

\paragraph{The gap left by extraction bounds.}
Abboud, Fischer, Kelley, Lovett and Meka (\afk) introduced grid
regularity decompositions for combinatorial Boolean matrix
multiplication~\cite{afklm}, building on grid norms from communication
complexity~\cite[Definition 4.1]{klm}. Kelley and Lyu~\cite[Lemma 3.2]{kl}
improved the extraction of dense submatrices when grid regularity fails.
For fixed error and grid order $d$, Cui, Liu and Woodruff (\clw)
obtained decompositions with $2^{O(d^2)}$ pieces~\cite{clw,full}.
Their extraction procedure can require $2^{\Omega(d^2)}$ rectangles,
yet the same input admits a column-by-column decomposition into
$2^{O(d)}$ rectangles~\cite[Sections 1.3 and 4.4]{full}.
Could a different choice of pieces always avoid the quadratic exponent?

\paragraph{Lower bounds for arbitrary lists.}
At threshold $2^{-d}$ we exhibit inputs forcing $2^{\Omega(d^2)}$ pieces
even if we require only the original total mass or more. For one matrix
we count edges and allow area multiplier $d+2$. For products we count
paths and allow any fixed potential multiplier $\Lambda\ge128$.

More generally, varying $\Lambda$ in~\eqref{eq:budget} at fixed grid order,
we show that the worst-case minimum length $K$ satisfies
\[
  \log_2 K=\Theta\!\left(d\left(1+
    \max\{0,d-2\log_2\Lambda\}\right)\right),\qquad \Lambda\ge128 .
\]
The lower bound allows pieces to repeat some paths and omit others
as long as the total count reaches the input total. The upper bound
assigns each path exactly once. The two requirements thus give the
same order for $\log K$ even though their optimizers can differ
(Theorem~\ref{thm:eq}).

\paragraph{Why keep the grid order fixed?}
For any list meeting~\eqref{eq:budget}, the low-density scan in the
full version of \clw~\cite[Section 6]{full} visits at most
$\Lambda 2^{-d/2}m^3$ candidates by~\eqref{eq:sparse}. Single right edges
are charged separately. At $\Lambda=2^{d/3}$ this saves a factor of $2^{d/6}$
over $m^3$, yet $\log K$ remains quadratic. At $\Lambda=2^{d/2}/d$ it drops
to order $d\log d$, and at $2^{d/2}$ to order $d$. The regularity test
stays the same. Lowering its order can turn a failing matrix into a
passing one (Section~\ref{sec:upper}).

\paragraph{Where the lower bound ends.}
In our main construction the left matrix is all ones and every
column of the right matrix is nonempty. If the goal is only to
preserve the Boolean product, retain a single incident edge per
right column. The product is still all ones, and for side length
$m\ge 2^d$ this is one sparse piece. The representation of witnesses
is essential to our bounds. They give no running-time lower bound
for Boolean matrix multiplication.

\paragraph{Proof ideas.}
Sampling the same row twice in the grid test forces a density lower bound
for each nonempty regular piece. We choose a finite-field incidence matrix
so that mixing then bounds the number of edges any such piece can retain.
This argument survives arbitrary edge deletions. The budget controls the
combined contribution of the low-density pieces. Choosing the field size
balances the two bounds.
For one matrix the upper bound follows from the \clw{} rectangle search
and an area estimate. For products we keep the local \clw{} recursion
but stop as soon as the budget permits grouping middle vertices. At the
last step the densities at the parent control how far a branch can jump.

\section{Models and results}\label{sec:models}
All logarithms are to base two, except for $\ln$. Fix
$\eps=1/160$ and an even integer $d\ge640$. Write
$\delta=2^{-d}$, $D=2^d$ and $c=1+\eps$.
All domains are finite and nonempty. For a binary matrix $M$ on $U\times V$,
write $\den(M)=\E_{u,v} M(u,v)$ for its density. Define
\begin{equation}\label{eq:grid}
 \|M\|_{U(2,d)}^{2d}
   =\E_{u,u'}\left(\E_v M(u,v)M(u',v)\right)^d .
\end{equation}
The indices $u,u'$ are independent and uniform, so they can coincide.
We call $M$ \emph{grid-regular} if
$\|M\|_{U(2,d)}\le c\den(M)$. It has \emph{minimum degree} if
$\E_v M(u,v)\ge(1-\eps)\den(M)$ for every $u$.
Both tests use the actual matrix on the indicated domain, after any
edges have been deleted.

\subsection{One matrix}
A piece of $M$ consists of subsets $U_i,V_i$ (both nonempty) and a binary matrix
$M_i\le M[U_i,V_i]$ entrywise. Its area is $|U_i||V_i|$. We extend it
by zero when summing on the original domain. Fix an integer $8\le t\le d$.
We require
\[
 M=\sum_i M_i,\qquad
 \sum_i |U_i||V_i|\le(t+2)|U||V|.
\]
Each piece has density at most $2^{-t}$ or is grid-regular and has
minimum degree. Let $\Kt(d,t)$ be the supremum over inputs of the minimum
number of pieces. We keep the grid order at $d$ as $t$ varies.

\begin{theorem}[One matrix]\label{thm:two}
Uniformly for $8\le t\le d$,
\[
 \log \Kt(d,t)=\Theta(dt).
\]
At $t=d$ the lower bound can be taken to be $d^2-O(d\log d)$.
For both lower bounds one may drop minimum degree and replace the matrix
identity by $\sum_i \nnz(M_i)\ge\nnz(M)$, retaining the support and area
conditions.
\end{theorem}

Here $\nnz$ counts ones. At $t=d$ the area bound agrees with that
of \afk~\cite[Theorem 3.3]{afklm}. In the version with one sparse
remainder, even the area condition can be dropped
(Corollary~\ref{cor:single}).

\subsection{Matrix products}
Let $A$ be binary on $X\times Y$ and $B$ binary on $Y\times Z$,
where $|X|=|Y|=|Z|=m$. We use a nonempty finite indexed list of pieces
$(X_i,Y_i,Z_i,A_i,B_i)$ with nonempty subsets of the original domains
and binary matrices
\[
 A_i\le A[X_i,Y_i],\qquad B_i\le B[Y_i,Z_i].
\]
Write $x_i,y_i,z_i$ for the domain sizes, $V_i=x_iy_iz_i$, and
$a_i,b_i$ for the two densities. A piece is admissible if either
\begin{itemize}
\setlength{\itemsep}{1pt}
\item $\min(a_i,b_i)\le\delta$ or $y_iz_i<D$ \emph{(sparse)}, or
\item $a_i,b_i>\delta$ and both $A_i$ and $B_i^\trans$ are grid-regular
and have minimum degree \emph{(regular)}.
\end{itemize}
These are the conditions of \clw~\cite[Definition 1.2 and Theorem 1.3]{clw}.
For $\beta=\den(B)$, we vary the multiplier in their potential bound.
\begin{equation}\label{eq:budget}
 \cost=\sum_i\phi_i,\qquad
 \phi_i=(a_ib_i)^{1/4}V_i,\qquad
 \cost\le\Lambda\beta^{1/4}m^3.
\end{equation}
Repeated entries of a list contribute with multiplicity to both the
number of pieces and the potential.

A path is a triple $(x,y,z)$ with $A(x,y)B(y,z)=1$. Write $P_i$ for
the number of paths in piece $i$, equivalently the sum of all entries
of its ordinary integer product $A_i B_i$. We distinguish three
requirements, in increasing order of strength.
\begin{description}
\setlength{\itemsep}{2pt}
\item[Mass.] $\sum_i P_i\ge P_0$, where $P_0=\sum_{x,z}(AB)_{xz}$.
Each occurrence counts, even if another piece contains the same triple.
\item[Integer product.] $AB=\sum_i A_iB_i$ over the integers, extending
each product by zero outside $X_i\times Z_i$.
\item[Path partition.] Each original triple occurs in exactly one piece.
\end{description}
For each requirement we minimize the length of the list for the given
input and then take the supremum over $m,A,B$. The three worst-case
minima satisfy $\Kw(d,\Lambda)\le\Ki(d,\Lambda)\le\Kp(d,\Lambda)$.
A zero product can always be represented by one zero piece.
In particular, the lower bound for $\Kw$ quantifies over all admissible
lists meeting the mass requirement, irrespective of the procedure
that generated them.

\paragraph{What the three requirements distinguish.}
A path partition implies integer equality, which implies mass by summation.
Covering every triple at least once also implies mass, but allows repetitions.
It is distinct from both exact conditions. For $A=B=J$ and $m\ge2$, repeat
$m$ times the piece on $X,\{1\},Z$ with both matrices all ones.
Every output entry has the correct integer count $m$, yet no triple through
another middle vertex occurs. Conversely, take all $m$ singleton-middle
pieces once and repeat the first. This covers every triple but overcounts
every entry. A single such piece preserves Boolean support while missing
the mass target. To see that mass need not imply integer equality, again take $m\ge2$ and use
$A=J$ and $B=I_m$. Repeat the piece on $X,\{1\},\{1\}$ exactly
$m$ times, keeping its two all-ones matrices. This gives the required
$m^2$ paths, all ending at the first output column.
These examples concern admissibility before imposing a budget.
In what follows, the three requirements always refer to the displayed list
above, excluding coverage alone and Boolean support.

\begin{theorem}[Matrix products]\label{thm:three}
For every $\Lambda\ge128$, put $g=(d-2\log\Lambda)_+$, where
$w_+=\max\{w,0\}$. For each $K\in\{\Kw,\Ki,\Kp\}$,
\begin{equation}\label{eq:main}
 \log K(d,\Lambda)=\Theta\bigl(d(1+g)\bigr).
\end{equation}
The constants are independent of $d$ and $\Lambda$. The lower bound
continues to hold with the weaker budget $\cost\le\Lambda m^3$.
The upper bound also satisfies the stricter sparse-piece rule that
replaces $y_iz_i<D$ by $\nnz(B_i)\le1$.
\end{theorem}

\paragraph{Input size and scan cost.}
For each prescribed side length $m\ge D$, the exponent in
\eqref{eq:main} becomes $\Theta(\min\{\log m,d(1+g)\})$
under either sparse exception (Theorem~\ref{thm:fixed}).
Smaller domains can distinguish the rules. If instead we allow at
most $\sigma m^3$ candidate visits in the two sparse loops of the
full version of \clw{} for every query, the exponent for $m\ge D$ is
\[
  \Theta\!\left(\min\{\log m,\ d(1+\log(1/\sigma))\}\right),
  \qquad 128\,2^{-d/2}\le\sigma\le1 .
\]
The list is chosen before the query. Theorem~\ref{thm:scan} gives
the precise statement including the feasibility threshold for small
inputs.

\paragraph{Conventions for the two versions of \clw.}
The single-edge exception is used in the full version of \clw~\cite{full}.
Indeed, if $\nnz(B_i)\le1$ and $y_iz_i\ge D$, then $b_i\le\delta$.
The full version uses grid order twice its lowercase parameter and a
potential multiplier of $128$. We take that parameter to be $d/2$.
The condensed version~\cite[Theorem 1.3]{clw} uses order $d$ and
multiplier $1024$. Throughout, $D$ denotes $2^d$, never the order.

\paragraph{The transition at fixed order.}
The following regimes illustrate the uniformity in~\eqref{eq:main}.
\begin{center}
\begin{tabular}{@{}ll@{}}
\toprule
Allowed multiplier & Worst-case $\log K$\\
\midrule
$128\le\Lambda\le 2^{(1/2-\eta)d}$, fixed $0<\eta<1/2$
 & $\Theta_\eta(d^2)$\\
$\Lambda=2^{d/2}/d$ & $\Theta(d\log d)$\\
$\Lambda=\lambda 2^{d/2}$, fixed $\lambda>0$ & $\Theta_\lambda(d)$\\
\bottomrule
\end{tabular}
\end{center}
Thus, for $\Lambda\ge128$, a uniform $2^{O(d)}$ bound holds exactly
when $\Lambda=\Omega(2^{d/2})$.
The bounds also apply to $\Lambda\beta^\theta m^3$ for every
$0\le\theta\le1/4$ by monotonicity, interpreting $\beta^0=1$.

\section{A bound on every regular piece}\label{sec:capacity}
We first isolate the property of the grid norm that makes a lower
bound possible. Only the right-hand matrix will need this property in
the product problem.

\begin{lemma}[Repeated row]\label{lem:diag}
If a binary matrix $C$ with $z$ rows and density $b>0$ is grid-regular,
then $b\ge c^{-2} z^{-1/d}$.
\end{lemma}
\begin{proof}
Let $b_i$ be the fraction of ones in row $i$. The summands in
\eqref{eq:grid} are nonnegative. Keeping only equal row indices and
using $C_{it}^2=C_{it}$ gives
\[
  (cb)^{2d}\ge \|C\|_{U(2,d)}^{2d}
  \ge \frac{1}{z^2}\sum_{i=1}^z b_i^d \ge \frac{b^d}{z}.
\]
The last step uses Jensen's inequality. Divide by $b^d$ and take
$d$th roots.
\end{proof}

\paragraph{The incidence matrix.}
Fix a prime power $q$ and an integer $n\ge2$. Set
$m=q^n$ and $p=1/q$. Index rows by $(u,i)$ and columns by $(v,j)$
in $\F_q^{n-1}\times\F_q$, and put
\begin{equation}\label{eq:matrix}
 M_{(u,i),(v,j)}=\one[\,u\cdot v=i+j\,].
\end{equation}
For each fixed $v$ a row has exactly one neighbor of the form $(v,j)$.
By symmetry all row and column sums are $pm$.

\begin{lemma}[Incidences]\label{lem:mix}
Let $J$ be the $m$-by-$m$ all-ones matrix and $H=M-pJ$. Then
\begin{equation}\label{eq:gram}
 H^\trans H=mp\,\operatorname{diag}_{v\in\F_q^{n-1}}
      (I_q-J_q/q),
\end{equation}
where $J_q$ is the $q$-by-$q$ all-ones matrix. In particular, any
$z$ rows and $y$ columns contain at most
\begin{equation}\label{eq:mix}
 pyz+\sqrt{mpyz}
\end{equation}
ones, even before deleting edges.
\end{lemma}
\begin{proof}
Columns with the same $v$ and different intercepts have disjoint
supports. For $v\ne v'$, a common neighbor must satisfy
$u\cdot(v-v')=j-j'$. This gives $q^{n-2}$ choices of $u$, each
determining $i$. Centering subtracts $mp^2$ from every column inner
product, giving~\eqref{eq:gram}. Each diagonal block after removal of
the factor $mp$ is an orthogonal projection. Taking the inner product
of $H$ with the two indicator vectors gives~\eqref{eq:mix}.
\end{proof}

The exact constant in~\eqref{eq:mix} also follows from the design
inequality of Haemers~\cite[Theorem 3.1.1(i) and the remark following
its proof]{haemers}, in the form given by Lund and Saraf~\cite[Theorem 1]{lund}.
In the full affine hyperplane design, the numbers of hyperplanes through
one point and through two distinct points differ by $q^{n-1}=mp$.
Restrict the bound to the hyperplanes in~\eqref{eq:matrix}. Vinh's related estimate
\cite[Theorem 5]{vinh} has a $1+o(1)$ factor in the error term.
The direct calculation above also gives the kernel in~\eqref{eq:gram}.

\begin{lemma}[Capacity]\label{lem:cap}
Suppose that
\begin{equation}\label{eq:gap}
 h_m:=c^{-2}m^{-1/d}\ge\kappa p,\qquad \kappa>1.
\end{equation}
For every grid-regular binary submatrix supported on a restriction of
$M$, its number $E$ of ones satisfies
\[
 E\le\frac{\kappa}{(\kappa-1)^2}\,m.
\]
In particular $E\le2m$ for $\kappa=2$ and $E<m/2$ for $\kappa=15/4$.
\end{lemma}
\begin{proof}
Assume $E>0$. For a retained matrix on $z$ rows and $y$ columns,
Lemma~\ref{lem:diag} gives $E\ge h_m yz$. With $G=pyz$ we have
$G\le E/\kappa$, while Lemma~\ref{lem:mix} gives $E-G\le\sqrt{mG}$.
Hence $(1-1/\kappa)^2 E^2\le mE/\kappa$.
\end{proof}

The two estimates act on different matrices. The grid condition applies
to the retained edges. The incidence estimate applies to their original
support. This observation is what permits arbitrary edge deletion.

\section{The area constraint for one matrix}\label{sec:two}

\begin{proof}[Proof of Theorem~\ref{thm:two}, lower bound]
Take $M$ from~\eqref{eq:matrix}, with
\[
 s=t-\ceil{\log(2(t+2))},\qquad q=2^s,\qquad n=d/2 .
\]
For $t\ge8$ we have $\log(4(t+2))\le 2t/3$ (check $t=8$ and compare
derivatives). Thus $s\ge t/3$, so $s\ge3$ and
$h_m/p=c^{-2}2^{s/2}>2$. Also $p\ge2(t+2)2^{-t}$.

Count pieces of density at most $2^{-t}$ first. By the area bound they
contain at most $(t+2)2^{-t}m^2\le pm^2/2$ ones in total, counting
repetitions. Every other piece contains at most $2m$ ones by
Lemma~\ref{lem:cap}. The required mass $pm^2$ therefore forces
\[
 K\ge pm/4,\qquad \log K\ge s(d/2-1)-2=\Omega(dt).
\]
For $t=d$, keep the same $s$ and take $n=d-3$. Since
$s=d-O(\log d)$ and $s\ge d/2$, we have
$h_m/p=c^{-2}2^{3s/d}>2$. This gives
$\log K\ge s(d-4)-2=d^2-O(d\log d)$.
\end{proof}

\begin{proof}[Proof of Theorem~\ref{thm:two}, upper bound]
For $t=d$ the piece count already follows from the uncapped decomposition
of \clw{} (\clwsource{896}{898}). For general $t$ we apply their rectangle
search~\cite[Section 4.3]{full} with order $d$, lower threshold
$\tau=2^{-t}$ and density cap $2$, and account for the total area.
If the current residual
has density $v>\tau$, the search returns a grid-regular rectangle with
minimum degree, local density $\mu\ge2^S v$, and relative area at least
\begin{equation}\label{eq:area}
 \frac13\left(\frac{\eps}{48}\,2^{-2d}\right)^l
             2^{-Sd}\,2^{-2dl},
 \qquad l\le 1+\frac{2\log(2/\tau)}{\eps}.
\end{equation}
The cap cannot be reached. Since $\mu\le1$, we have $S\le t$. Also $l=O(t)$.
Thus~\eqref{eq:area} is $2^{-O(dt)}$ or larger. Remove the retained
edges and repeat. Each removal decreases density on the original domain
by at least $2^{-O(dt)}\tau$, giving $2^{O(dt)}$ removals. Return
the final residual on the original domain as one sparse piece.

To check the area constraint, let $v_i,v_{i+1}$ be the densities
immediately before and after removal $i$, and let $w_i$ be its relative
area. For every removal except the last,
\[
 w_i=\frac{v_i-v_{i+1}}{\mu_i}
 \le\frac{v_i-v_{i+1}}{v_i}\le \ln(v_i/v_{i+1}).
\]
These terms sum to at most $\ln(1/\tau)$. The last rectangle and the
residual each add at most one. The total is at most $2+t\ln 2\le t+2$,
including the case of no removals.
\end{proof}

\begin{corollary}[One sparse remainder]\label{cor:single}
Suppose that one full-domain residual of density at most $2^{-d}$
is allowed and all other pieces must be grid-regular. With no bound on
total area, some matrix requires at least $2^{(d-1)(d-3)-2}$ pieces.
The worst-case minimum is $2^{\Theta(d^2)}$, even if the regular pieces
must also have minimum degree.
\end{corollary}
\begin{proof}
Take $q=2^{d-1}$ and $n=d-2$. Now $p=2\delta$ and
$h_m/p=c^{-2}2^{2(d-1)/d}>2$. The residual contains at most half the
ones and each other piece contains at most $2m$. The upper bound follows
from the preceding construction at $t=d$.
\end{proof}

Some restriction on the sparse part is essential. On a domain of area
$N\ge D$, one can always partition the edges into groups of size at
most $\floor{N/D}$ and use at most $2D$ sparse pieces, all on the same
domain. For $N<D$ single edges on singleton domains suffice.

\section{Lower bound for matrix products}\label{sec:three-lower}
Take $A=J$ and the unpadded $B^\trans=M$ from~\eqref{eq:matrix}.
Every entry of the integer product $AB$ is $pm$ by the common row
sum of $M$, so the mass requirement is
\begin{equation}\label{eq:mass}
 \sum_i P_i\ge pm^3 .
\end{equation}
No other property of the output will be used in this section.

\begin{proof}[Proof of Theorem~\ref{thm:three}, lower bound]
Suppose first that $g\ge10$. Set $s=\floor{g/2}-1$, $q=2^s$ and $n=d/2$.
We have $s\ge4$, $m>D$ and $h_m/p=c^{-2}2^{s/2}>2$.

For a piece of density $\min(a,b)\le\delta$, every left edge extends
to at most $z$ paths and every right edge to at most $x$. The sparse
scanning inequality of \clw~\cite[Section 6]{full} therefore gives
\begin{equation}\label{eq:sparse}
 P\le \min(a,b)V \le \sqrt{\delta}\,(ab)^{1/4}V .
\end{equation}
Indeed, write the minimum as the product of its powers $1/2,1/4,1/4$
and bound the last two factors separately. By the weaker budget in
Theorem~\ref{thm:three}, such pieces contribute at most
\[
 \sqrt{\delta}\,\Lambda m^3=2^{-g/2}m^3\le pm^3/2.
\]
A remaining piece with $yz<D$ contains fewer than $mD<m^2$ paths.
Otherwise $B_i^\trans$ is grid-regular. Its right edges number at most
$2m$ by Lemma~\ref{lem:cap}, so it contains at most $2m^2$ paths.
Charging each piece once, \eqref{eq:mass} yields
\[
 K\ge pm/4,\qquad \log K\ge s(d/2-1)-2=\Omega(dg).
\]

For $0\le g<10$ take $q=16$ and $n=d/2$. Then $m=2^{2d}$ and
$h_m/p=4c^{-2}>2$. Each low-density piece has at most $\delta m^3$
paths. The other two bounds above are smaller than $\delta m^3$.
Thus $K\ge p/\delta=2^{d-4}$ regardless of the budget. Together the
two cases prove the claimed uniform lower bound.
\end{proof}

\paragraph{Two extensions of the obstruction.}
First, replacing $U(2,d)$ by $U(k,d)$ for $k\ge2$ while keeping the
remaining conditions cannot invalidate the lower bound. For a fixed
tuple of $d$ sampled columns let $W$ be the fraction of rows adjacent
to every sampled column. Then $\|M\|_{U(k,d)}=(\E W^k)^{1/(kd)}$,
which is nondecreasing in $k$. This does not supply a corresponding
upper bound for $k>2$.

Second, consider the unweighted volume restriction
$\sum_i V_i\le2(d+2)^2m^3$ in \afk~\cite[Theorem 3.1]{afklm}.
If the pieces must preserve the original edge support in the sense
of entrywise domination, take
$s=d-\ceil{\log(4(d+2)^2)}$, $q=2^s$, $n=d-3$. Then $h_m/p>2$ and
the low-density pieces carry at most $2(d+2)^2\delta m^3\le pm^3/2$
paths. Hence $\log K\ge s(d-4)-2=d^2-O(d\log d)$.
The upper
bound below concerns~\eqref{eq:budget}, which does not bound the
unweighted volume in this way.

\section{A stopping rule for the product decomposition}\label{sec:upper}

The main issue is the range $1\ll g\ll d$. Applying the original
decomposition with a smaller grid order would change the conclusion.
For example, let $d=2k$ with even $k\ge640$, and take $q=16$, $n=k$
in~\eqref{eq:matrix}. At order $k$, the row intersection calculation gives
\[
 \frac{\|M\|_{U(2,k)}^{2k}}{p^{2k}}
 =1-\frac{1}{pm}+\frac{p^{-k}}{m}\le 2 \le c^{2k}.
\]
At order $d$ the same matrix fails Lemma~\ref{lem:diag}, since
$c^{-2}m^{-1/d}=c^{-2}/4>1/16$. We keep the grid order unchanged.

At a constant multiplier, the \clw{} bound already gives
$\log K=O(d^2)$. At the other extreme, grouping the middle vertices
alone gives $\log K=O(d)$ for a sufficiently large multiple of $2^{d/2}$.
To interpolate, we use the remaining budget to decide when to group.
We must also count the children of a call whose next step can cross
the stopping depth.

\subsection{Grouping at a stopping node}

Consider a subproblem of sizes $x,y,z$, densities $a,b$ and volume $V=xyz$.
Splitting only the right edges into $N$ batches, as at the depth limit in
\clw~\cite[Section 5.4]{full} (\clwsource{1121}{1124}), costs a factor
$N^{3/4}$ in the potential estimate. We group by middle vertex and
restrict both sides. For $N$ groups on the full domains the factor
becomes $N^{1/2}$, since both sums of densities are controlled.

\begin{lemma}[Grouping by middle vertices]\label{lem:group}
With $u=\min(a,b)$ there is a path partition into admissible pieces with
\begin{equation}\label{eq:group}
 K_{\rm loc}\le 1+2Du,\qquad
 \cost_{\rm loc}\le(1+\sqrt{1+2Du})(ab)^{1/4}V .
\end{equation}
Every piece is either low-density or a pair of all-ones matrices.
\end{lemma}
\begin{proof}
Choose the side of smaller density. When that side is $A$, assign to
each middle vertex its column sum divided by $xy$. When it is $B$, use
its row sum divided by $yz$. The weights sum to $u$.

For each vertex of weight greater than $\delta/2$, make a piece on its
left neighbors, itself and its right neighbors. Omit empty products.
The two matrices are all ones, so the potential of this piece equals
its path count. Their total cost is at most the original path count,
which is at most $uV\le(ab)^{1/4}V$.

Group the remaining vertices in any order, closing a group as soon as
its weight reaches $\delta/2$. Every group has weight at most $\delta$.
For each group keep the three full domains, setting to zero both sets
of edges incident to middle vertices outside the group. The chosen
side now has density at most $\delta$. Every piece except possibly the
last uses at least $\delta/2$ of weight, proving the bound on $K_{\rm loc}$.
A path is assigned exactly once, by its middle vertex.

For the $N$ groups on full domains we have $\sum_i a_i\le a$ and
$\sum_i b_i\le b$. H\"older's inequality gives
\[
 \sum_i (a_ib_i)^{1/4}\le
 N^{1/2}\left(\sum_i a_i\right)^{1/4}
        \left(\sum_i b_i\right)^{1/4}.
\]
This proves~\eqref{eq:group}. If there are no paths we can use one
zero piece.
\end{proof}

\subsection{The properties used from the original recursion}

We record the local estimates that allow a subtree to be replaced.
They concern the full version~\cite[Sections 4.3 and 5]{full}.
Appendix~\ref{sec:interface} derives the following formulation from that
version, including the bounds on immediate children.

\begin{proposition}[Local estimates derived from the proof of \clw]\label{prop:interface}
A three-dimensional call has depth $h$, with original ceiling
$H=\ceil{3d/4}$, and a parameter $\alpha$ bounding every normalized
left column degree by $2\alpha$. In particular $a\le2\alpha$.
At the root $(h,\alpha)=(0,1)$. Define
\[
 W=128\,2^h(\alpha b)^{1/4}V .
\]
Whenever $\min(a,b)>\delta$ and $h<H$, the original step has the following
properties.
\begin{enumerate}
\setlength{\itemsep}{3pt}
\item Its direct pieces and child subproblems partition its paths. Each
local matrix uses only parent edges, direct pieces are admissible, and the column condition
holds in each child. If $\Phi_{\rm dir}$ is the potential of direct pieces
and $W_i$ are the budgets of all immediate children, then
\begin{equation}\label{eq:local}
 \Phi_{\rm dir}+\sum_i W_i\le W .
\end{equation}
\item One residual call has unchanged depth and domains, with strictly
fewer right edges. All other children have positive depth increments.
In any prefix of a chain of consecutive residual calls, the following
counts hold for some $Q=2^{O(d)}$. Direct pieces and ordinary children
number at most $Q$ each. Each of two types of density increase has
at most $Q2^{sd}$ children at each integer scale $0\le s\le d$.
\item Ordinary children have increment one. For a density increase at
scale $s$, the parent's current densities and parameter satisfy
\[
 2^s b\le1\quad\text{on the right},\qquad
 2^s\alpha\le2^{32}\quad\text{on the left}.
\]
The actual depth increment on either side satisfies
\begin{equation}\label{eq:jump}
 \Delta h\ge\min\{H-h,\ \max(1,\floor{3s/4-35})\}.
\end{equation}
\end{enumerate}
\end{proposition}

Only the first item is needed for the potential. A bound on the
potential of the original final list alone would not imply
\eqref{eq:local}.

\subsection{Stopping at a moving density threshold}

Set $t_0=\ceil g$ and $R=\ceil{t_0/2}+3$. At the entrance to every
three-dimensional call, including each residual call, compute
$r=\max(0,R-h)$. Apply the test
\begin{equation}\label{eq:stop}
 \boxed{\quad\text{If }\min(a,b)\le4^{-r},
       \quad\text{group the middle vertices and stop.}\quad}
\end{equation}
Otherwise take the original step, with its original increment.
The test does not alter the internal two-dimensional procedure or the
cube search. In particular, the actual depth may jump past $R$.

Since $\Lambda\ge128$, $t_0\le d-14$, and hence
\begin{equation}\label{eq:height}
 t_0+6\le2R\le d-7,\qquad R<H,\qquad D\le2^{t_0}\Lambda^2 .
\end{equation}
The new threshold is always at least $\delta$ and equals one at $r=0$.
Thus any expanded call satisfies the hypotheses of
Proposition~\ref{prop:interface}. Termination follows by lexicographic
descent in $(H-h,\nnz(B))$ with $B$ the current right matrix.

\begin{lemma}[Cost of stopping]\label{lem:stop}
The modified procedure on any call has potential at most
$\Lambda 2^h(\alpha b)^{1/4}V$ and partitions its paths.
\end{lemma}
\begin{proof}
At a stopped call put $w=\Lambda 2^h$. Since $h+r\ge R$,
\eqref{eq:height} and~\eqref{eq:stop} give
\[
 2Du\le2D\,4^{-r}\le w^2/32 .
\]
For $w\ge128$ we have $2(1+\sqrt{1+w^2/32})\le w$.
Now use~\eqref{eq:group} and $(ab)^{1/4}\le2(\alpha b)^{1/4}$.
This argument also covers $b=0$.

At an expanded call, let $\lambda=\Lambda/128\ge1$. Applying induction to
the children and using~\eqref{eq:local}, the modified cost is at most
\[
 \Phi_{\rm dir}+\lambda\sum_iW_i
 \le\lambda\left(\Phi_{\rm dir}+\sum_iW_i\right)\le\lambda W .
\]
Path partition follows from the local partition at each step.
\end{proof}

\subsection{Counting the last jump}

For a positive step ending below the original depth limit, \clw{} give the
bound $s<50\Delta h$. At the limit their count allows a factor
$2^{d^2}$ (\clwsource{1195}{1200}, in our notation). This would lose
the intermediate bounds when $1\ll g\ll d$. We use the failure of
the stopping test~\eqref{eq:stop} at the parent to bound the scale
even when only part of the increment fits.

\begin{lemma}[Truncated increments]\label{lem:clip}
At an expanded call with remaining height $r$, any child of positive
depth increment at scale $s$ satisfies
\[
 1\le j:=\min(r,\Delta h)\le r,\qquad s\le50j ,
\]
where ordinary children have scale zero.
\end{lemma}
\begin{proof}
We have $r\ge1$ and $a,b>2^{-2r}$. A right increase forces $s<2r$.
For a left increase, $2^s a\le2^{s+1}\alpha\le2^{33}$, so $s<2r+33$.
If $j=r$, both bounds imply $s<2r+33\le35j$.
If $j<r$, the original ceiling cannot have truncated the increment,
as $h+j<R<H$. By~\eqref{eq:jump}, $3s/4<j+36\le37j$.
\end{proof}

\begin{proof}[Proof of Theorem~\ref{thm:three}, upper bound]
Let $L_0=1+2D$, $G=2d+5$, and $B_0=GQ2^{50d}$, with $Q\ge1$ as in
Proposition~\ref{prop:interface}. We prove by induction on $r$ that the
number of output pieces is at most
\[
 F(r)=L_0B_0^r .
\]
A stopped call satisfies this bound by Lemma~\ref{lem:group}. Otherwise
contract the chain of residual calls until its first stopped call.
Throughout this chain $r$ is unchanged. Group the outputs and remaining
subproblems of the chain according to the following table.
\begin{center}
\begin{tabular}{@{}lcc@{}}
\toprule
Group & Number of groups & Items per group, at most\\
\midrule
Direct pieces & $1$ & $Q$\\
Ordinary children & $1$ & $Q$\\
Terminal residual call & $1$ & $1$\\
Left increases by scale & $d+1$ & $Q2^{sd}$\\
Right increases by scale & $d+1$ & $Q2^{sd}$\\
\bottomrule
\end{tabular}
\end{center}
The terminal residual call is a single item producing at most $L_0$
pieces. Assign it and each direct piece $s=0,j=1$ for counting only.
For every other item use Lemma~\ref{lem:clip}. Even if the item is
immediately stopped for low density, its final output count $k$ satisfies
$k\le F(r-j)$. Thus
\[
 2^{sd} k\le 2^{50dj}F(r-j)\le 2^{50d}F(r-1).
\]
The second inequality uses $B_0\ge2^{50d}$. Within any group $s$ is
fixed but $j$ may vary. Summing the last display over that group and
dividing by $2^{sd}$ gives at most $Q2^{50d}F(r-1)$ pieces. Summing
over the $G$ groups gives $F(r)$. This counts the terminal replacement
exactly once per chain.

At the root $\log F(R)=O(d)+O(d)R=O(d(1+g))$. Lemma~\ref{lem:stop}
gives~\eqref{eq:budget}. The original direct pieces and the grouped
pieces all satisfy the stricter sparse-piece convention whenever
they are not regular.
\end{proof}

\section{The critical budget on a fixed input}\label{sec:equality}

Theorem~\ref{thm:three} takes a worst case over inputs for each budget.
We now keep the incidence input fixed and allow any positive multiplier
in~\eqref{eq:budget}. This gives an exact threshold and illustrates how
integer decompositions can reuse witnesses.

Throughout this section, $A=J$, $B^\trans=M$, and
\begin{equation}\label{eq:assumptions}
 m>2D,\qquad h_m\ge15p/4,\qquad N:=p/\delta\in\N,\qquad N\mid pm.
\end{equation}
In particular $\beta=p$ and $N\mid m$. We first give a bound that is
sensitive to the distance from $\sqrt N$.

\begin{proposition}[Below the threshold]\label{prop:threshold}
Under~\eqref{eq:assumptions}, every admissible list satisfying the mass requirement
and~\eqref{eq:budget} has
\begin{equation}\label{eq:near}
 K\ge\max\left\{N,\ 2\left(1-\frac{\Lambda}{\sqrt N}\right)_+^2 pm\right\}.
\end{equation}
\end{proposition}

\begin{proof}
Low-density pieces have $P\le\delta m^3$. The remaining pieces have
$P\le m^2/2$ by Lemma~\ref{lem:cap} with $\kappa=15/4$ or the bound
$mD$ for small rectangles. Since $m^2/2<\delta m^3$, summing gives
$K\ge N$.

We refine the estimate on a low-density piece. For each of its $x$
starting vertices $v$, let $Y_v$ consist of its retained middle
neighbors. There are at most $p|Y_v|z+\sqrt{mp|Y_v|z}$ paths from
$v$, by Lemma~\ref{lem:mix}. Summing and using
$\sum_v |Y_v|=axy$, we obtain, for $L=paV$,
\begin{equation}\label{eq:weighted}
 P\le L+\sqrt{xmL}\le L+m\sqrt L .
\end{equation}
Put $U=\sqrt{\delta}\,p^{1/4}\phi$. Since $P\le\delta V$ and $P\le bV$,
\begin{equation}\label{eq:four}
 U^4=(\delta V)^2(bV)L\ge P^3L.
\end{equation}
We claim $4(P-U)_+\le m\sqrt P$. It suffices to consider $P>U$,
in which case~\eqref{eq:weighted} and~\eqref{eq:four} imply $0<L<P$.
Set $u=P^{1/4}$ and $v=L^{1/4}$. Then $U\ge u^3v$ and
\[
 u^4-v^4-4u(u-v)v^2=(u-v)^2(u^2+2uv-v^2)\ge0 .
\]
Together with $u^4-v^4\le mv^2$ this gives $4u(u-v)\le m$.
Multiply by $u^2$ to obtain the claim.

It follows that every piece obeys $2(P-U)_+^2\le m^2 P$.
For the remaining pieces this uses only $P\le m^2/2$.
For $\Lambda\le\sqrt N$ set $\xi=1-\Lambda/\sqrt N$ and
$T=\sum_i P_i\ge pm^3$. Since
$\sum_i U_i\le\Lambda\sqrt{\delta p}\,m^3\le(1-\xi)T$, we have
\[
 \xi^2 T^2
 \le\left(\sum_i(P_i-U_i)_+\right)^2
 \le K\sum_i(P_i-U_i)_+^2\le Km^2 T/2 .
\]
This proves the second bound. For larger $\Lambda$ it is vacuous.
\end{proof}

\begin{corollary}[A uniform quantitative bound]\label{cor:linear}
For the normalized potential~\eqref{eq:budget} and $\Lambda\ge128$,
\[
 \log\Kw(d,\Lambda)\ge\max\{d-4,\;dg-6d-3\}.
\]
\end{corollary}
\begin{proof}
The choice $q=16$, $n=d/2$ in Section~\ref{sec:three-lower} gives
the first term at any budget. For $g\ge6$ take
$s=\floor g-1\ge5$, $q=2^s$ and $n=d-\ceil{2d/s}$.
Then $sn\ge sd-2d-s>d+1$, $s(n-1)\ge d-s$ and
$h_m/p=c^{-2}2^{s(d-n)/d}\ge4c^{-2}$. These verify~\eqref{eq:assumptions}.
Also $\Lambda/\sqrt N=2^{(s-g)/2}\le1/\sqrt2$, so
Proposition~\ref{prop:threshold} gives $K\ge pm/8$. Consequently
$\log K\ge s(n-1)-3\ge sd-2d-2s-3\ge dg-6d-3$.
For $g<6$ the second term is negative.
\end{proof}

\begin{theorem}[Equality and multiplicities]\label{thm:eq}
Under~\eqref{eq:assumptions}, the minimum length with unrestricted
potential is $N$ for each of the three requirements. Among lists of
length $N$, the minimum potential is $\sqrt N\,p^{1/4}m^3$ in all
three models.

In each model, every list minimizing length first and potential second
consists of $N$ full-domain pieces.
Each keeps all original edges on both sides of some $m/N$ middle
vertices and deletes every other edge. Write $n_{v,j}$ for the number
of pieces using middle vertex $(v,j)$. Such a list preserves the integer
product if and only if
\begin{equation}\label{eq:mult}
 n_{v,j}=c_v\ \text{for every }j,\qquad
 c_v\in\{0,\ldots,N\},\qquad \sum_v c_v=pm .
\end{equation}
Every pattern in~\eqref{eq:mult} occurs for integer equality.
A list of the stated form partitions paths if and only if
$n_{v,j}=1$ for every $(v,j)$.
\end{theorem}

\begin{proof}
Partition the middle domain equally into $N$ groups. For each group
use the full domains, retaining all edges at its vertices and zeroing
the rest. Then $a=1/N$ and $b=p/N=\delta$, so every piece is sparse.
The paths are partitioned and the sum of the potentials is
$N(p/N^2)^{1/4}m^3=\sqrt N\,p^{1/4}m^3$.

Conversely, $K=N$ and $\sum_iP_i\ge pm^3$ force every piece to contain exactly
$\delta m^3$ paths, by the first paragraph of the proof of
Proposition~\ref{prop:threshold}. Only a low-density piece can do this.
From $P\le\delta V$ all domains are full. If $a\le\delta$, then
$P\le pa m^3<\delta m^3$, since every middle vertex has just $pm$
original right neighbors. Hence $b=\delta$.
Equality in $P\le bV$ forces every middle vertex with a retained
right edge to have a full left column. There are at least
$\delta m^2/(pm)=m/N$ such vertices. This proves $a\ge1/N$ in each
piece and gives the lower bound on potential. Equality forces exactly
$m/N$ active vertices, each with all its right edges and all its left
edges, with no other left edges. Conversely, for mass alone any $N$
such pieces attain the minimum potential at length $N$, since each
contributes $\delta m^3$. Their active sets need not partition the
middle domain when $N>1$.

For a list of this form let $f=(n_{v,j}-1)_{v,j}$. Integer correctness
is precisely $Mf=0$. The constant column sum gives $\sum_{v,j}f_{v,j}=0$,
so $Hf=0$ for $H=M-pJ$. By~\eqref{eq:gram}, $f$ is constant on each
set of $q$ middle vertices with the same $v$. This proves necessity
of~\eqref{eq:mult}. Conversely, every row sees exactly one intercept
$j$ for each $v$, proving sufficiency.

To realize any such pattern, write each vertex $(v,j)$ consecutively
$c_v$ times in a sequence. Distribute the sequence cyclically among
$N$ groups. A run has length at most $N$, so no group contains a
duplicate vertex. The total length is $q\sum_v c_v=m$, giving the
required group sizes. Finally, every original middle vertex lies on
a path, which proves the path partition criterion.
\end{proof}

\begin{figure}[htbp]
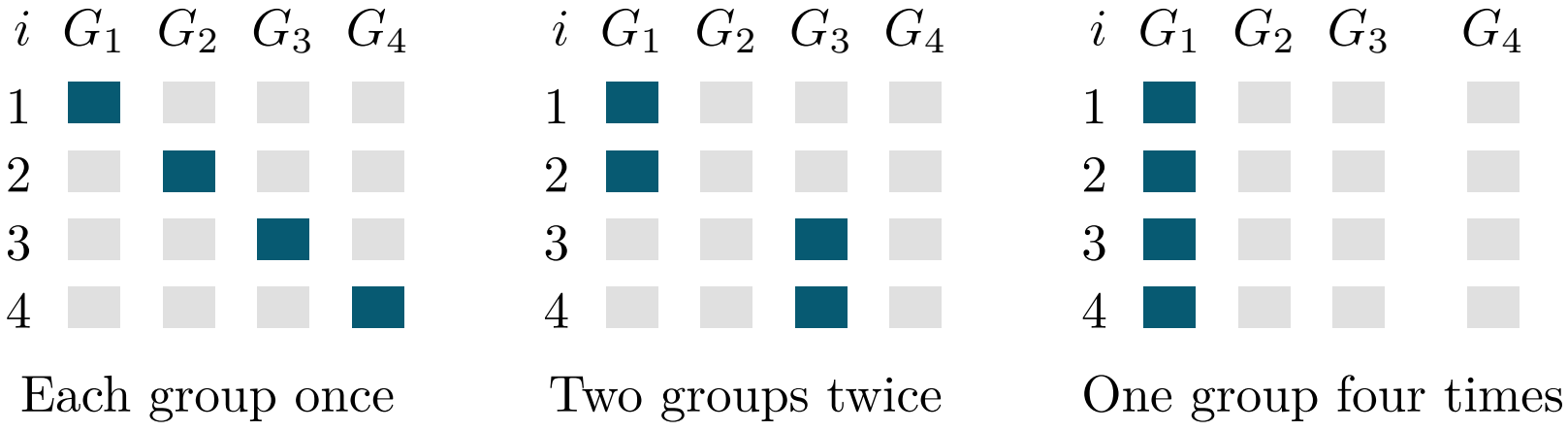

\centering
\begingroup
\newcommand{\hit}{\textcolor{link}{\rule{10pt}{8pt}}}
\newcommand{\blankcell}{\textcolor{black!12}{\rule{10pt}{8pt}}}
\newcommand{\rowa}{\hit&\blankcell&\blankcell&\blankcell}
\newcommand{\rowb}{\blankcell&\hit&\blankcell&\blankcell}
\newcommand{\rowc}{\blankcell&\blankcell&\hit&\blankcell}
\newcommand{\rowd}{\blankcell&\blankcell&\blankcell&\hit}
\newcommand{\grouphead}{i&G_1&G_2&G_3&G_4\\[2pt]}
\small
\setlength{\arraycolsep}{3pt}
\renewcommand{\arraystretch}{1.1}
\(\begin{array}{rcccc}
\grouphead
1&\rowa\\2&\rowb\\3&\rowc\\4&\rowd\\[3pt]
\multicolumn{5}{c}{\text{Each group once}}
\end{array}\qquad
\begin{array}{rcccc}
\grouphead
1&\rowa\\2&\rowa\\3&\rowc\\4&\rowc\\[3pt]
\multicolumn{5}{c}{\text{Two groups twice}}
\end{array}\qquad
\begin{array}{rcccc}
\grouphead
1&\rowa\\2&\rowa\\3&\rowa\\4&\rowa\\[3pt]
\multicolumn{5}{c}{\text{One group four times}}
\end{array}\)
\endgroup
\caption{Row $i$ marks the group retained by piece $i$.
For integer equality all three lists have minimum length $N=4$
and minimize potential among lists of that length.
Only the first partitions paths.}
\label{fig:groups}
\end{figure}

\paragraph{Three shortest lists.}
Take $q=2^{d-2}$ and $n=d-3$. Then $N=4$, $4\mid pm$, $m>2D$
and $h_m/p=c^{-2}2^{3(d-2)/d}>15/4$. Divide the $pm$ possible
$v$-indices into four equal groups and include every intercept for
each index in its group. Each group now has $m/4$ middle vertices.
A piece keeping one group contributes exactly $pm/4$ to every output
entry, regardless of which group it keeps. Figure~\ref{fig:groups}
shows how four such pieces can differ on the underlying paths.

\paragraph{An example at a particular budget.}
Let $q=2^{d-24}$ and $n=d-3$. The conditions~\eqref{eq:assumptions}
hold with $N=2^{24}$. At $\Lambda=1024$,~\eqref{eq:near} forces
$K\ge(9/8)pm=(9/8)2^{(d-24)(d-4)}$. At $\Lambda=4096$ exactly
$2^{24}$ pieces suffice. For integer equality or mass one can repeat
a single piece $N$ times by taking $c_v=N$ on $pm/N$ indices and zero elsewhere, as
in the rightmost pattern of Figure~\ref{fig:groups}. The threshold
$4096$ belongs to this input family. At that same budget a different
choice of input still gives the quadratic exponent in
Theorem~\ref{thm:three}.

\paragraph{Changing the representation.}
For this unpadded input every column of $B$ is nonempty.
If only Boolean support is required, keep one incident middle vertex
per column and leave $A$ unchanged. This gives one
sparse piece, since $1/m\le\delta$. Its potential is $m^{-1/4}m^3$,
which is at most $p^{1/4}m^3$ because $pm\ge1$.
If integer coefficients are free,
fix one $v$ and use one all-ones piece per intercept $j$ on all starting
vertices, the singleton $(v,j)$ and its right neighbors. These $q$
neighborhoods partition the output columns. Giving each piece
coefficient $pm$ produces the integer product using $q$ distinct
pieces, whereas its expanded list has length $m$. Both changes show
why the counting convention matters.

\section{Bounds at a prescribed side length}\label{sec:fixed}

In Theorem~\ref{thm:three} the adversary chooses the side length. In an algorithm
one often fixes $m$ first. Write $K_S(m)$ and $K_F(m)$ for the worst minimum at
that size with budget~\eqref{eq:budget}, using respectively the small-domain
exception $yz<D$ and the single-edge exception $\nnz(B_i)\le1$. The low-density
alternative remains in both definitions. Suppress $d,\Lambda$ and choose any one
of the three path requirements. As throughout, lists are nonempty.

\begin{theorem}[Fixed side length]\label{thm:fixed}
Let $\Lambda\ge128$ and $g=(d-2\log\Lambda)_+$. Uniformly over the parameters,
\[
\begin{array}{c|cc}
 &K_S(m)&K_F(m)\\ \hline
 m^2<D&1&m\\
 \sqrt D\le m\le D&\Theta(m^2/D)&\Theta(m)
\end{array}
\]
For $m\ge D$ and either convention $j\in\{S,F\}$,
\[
 \log K_j(m)=\Theta\bigl(\min\{\log m,d(1+g)\}\bigr).
\]
Moreover, for $g\ge16$ and $d\le\log m\le dg/8$,
$m^{1-4/d}/256\le K_S(m)\le K_F(m)\le m$.
\end{theorem}

\paragraph{Upper bounds.}
For each middle vertex on a path take its left and right neighbors as the two
outer domains. The resulting all-ones pairs partition the paths. Their total
potential is the number of paths, at most $\beta m^3$. A zero piece suffices in
the empty case. As $\beta\le \beta^{1/4}$, this meets the budget. Thus $K_S(m)\le
K_F(m)\le m$. For large $m$ take the better of this and Theorem~\ref{thm:three}.
If $m<D$, split the output columns into groups of size at most
$k=\floor{(D-1)/m}\ge D/(2m)$, retaining the full left matrix. Each group
satisfies $yz\le mk\le D-1$. For weights $w_i=z_i/m$, the potential divided by
$m^3$ is
$a^{1/4}\sum_i w_i b_i^{1/4}\le\beta^{1/4}$ by concavity. This uses at most
$1+2m^2/D$ pieces, just one if $m^2<D$. Each path is assigned by its output
column.

\paragraph{The small regime.}
For $A=B=I_m$, $m^2<D$, low density forces one side to be empty. A regular right
side is supported on a matching, so $b\le1/z$. Lemma~\ref{lem:diag} implies
$z^{1-1/d}\le c^2$, forcing $z=1$. Such a piece, like a single-edge exception,
carries at most one path. Thus even mass preservation needs $m$ pieces under the
full rule. The strict inequality in $m^2<D$ is essential to the empty-side
argument.

\begin{lemma}[Independent edge deletions after copying]\label{lem:copy}
Let $M_0$ be~\eqref{eq:matrix} of side $m_0=q^n\le m$, $q=2^s$, $p=1/q$, $n\ge2$.
Copy every row and column $T_0=\floor{m/m_0}$ times, replacing each one by a full
square, and append zero rows and columns at the end to obtain $B^\trans$. Take
$A=J$. For a positive-density regular right piece of size $z$ by $y$ after
transposition, write $b$ for its retained density and $H_0$ for the original
support density on the same domains. Then
\begin{equation}\label{eq:clone}
 H_0\ge c^{-2}m_0^{-1/d},\qquad
 c^{-2}m_0^{-1/d}\ge2p\quad\Longrightarrow\quad P_i\le 2m^3/m_0 .
\end{equation}
\end{lemma}
\begin{proof}
Group selected rows by original type. For type $j$ let $w_j$ be its fraction of
all selected rows, $S_j(v)$ its original support indicator and $f_j(v)$ the
fraction retaining column $v$. Padding columns contribute zero to both functions
and remain in the average. Omit padding rows without renormalizing the weights,
so $\sum w_j\le1$. Put $u_j=\E_v f_j(v)^2$. By Cauchy--Schwarz and $f_jS_j=f_j$,
\[
 b^2=\left(\sum_j w_j\E_v f_j S_j\right)^2\le H_0\sum_j w_j u_j .
\]
Keep only same-type row pairs in the grid moment. Two independent rows of type
$j$ share an expected fraction $u_j$ of their neighbors. Jensen's inequality,
Cauchy--Schwarz on the $m_0$ types and Jensen again with missing weight at zero
give
\[
 (cb)^{2d}\ge\sum_jw_j^2 u_j^d
 \ge m_0^{-1}\left(\sum_j w_j u_j^{d/2}\right)^2
 \ge m_0^{-1}(b^2/H_0)^d .
\]
Cancel $b^{2d}$. For the selected copy counts $r,t$, each entry is at most $T_0$,
so $\|r\|_2^2\le T_0 z$ and $\|t\|_2^2\le T_0 y$. By~\eqref{eq:gram},
\[
 H_0 yz=r^\trans M_0t\le p yz+T_0\sqrt{m_0 p yz}.
\]
When $H_0\ge2p$, move the first term to the left, square and use $p/H_0\le1/2$.
This gives $H_0yz\le2T_0^2m_0$. At most $m$ paths use each retained right edge,
proving the claim.
\end{proof}

The first inequality can fail with $b$ in place of $H_0$. Use $q=16$, $n=d/2$ and
$T_0=16^d$. Inside one all-ones square retain a new incidence matrix of side
$T_0$ with field size 16 and dimension $d$. Its density is $1/16<c^{-2}/4$. Its
rows are equidegreed. Distinct first coordinates give common density $p^2$, equal
rows give $p$, and the remaining pairs give zero. Dividing its grid moment by
$p^{2d}$ therefore gives $1-1/(pT_0)+p^{-d}/T_0<2<c^{2d}$. The retained rows in
one type need not agree.

\begin{proof}[Remaining lower bounds for Theorem~\ref{thm:fixed}]
Use the input of Lemma~\ref{lem:copy} and write $a_0=T_0m_0$.
Each of the first $a_0$ columns of $B$ has exactly $p a_0$ ones,
since each original neighbor has $T_0$ copies. Later columns are zero.
Thus every row of the integer product has $a_0$ entries equal to
$p a_0$ followed by $m-a_0$ zeros. Its Boolean support has size $m a_0$.
The path mass is
\begin{equation}\label{eq:padded-mass}
 P_0=\sum_{x,z}(AB)_{xz}=m p a_0^2\ge pm^3/4 .
\end{equation}
Indeed $a_0\le m<(T_0+1)m_0\le2a_0$. For example, take $d=640$,
$m=2^{640}+1$, $q=16$ and $n=160$. Then $m_0=2^{640}$ and $T_0=1$,
so the final column vanishes. In every regime below we use only
$\sum_iP_i\ge P_0$ and, when needed, $\cost\le\Lambda m^3$. All
piece counts include repetitions.

For $\sqrt D\le m\le D$, take $s=4$ and $n=\floor{(\log m)/4}$. Then $m/16<m_0\le
m$ and the premise of~\eqref{eq:clone} holds. A regular piece carries at most
$32m^2$ paths. Low density gives at most $m^3/D\le m^2$. A single right edge
gives at most $m$, and a small rectangle gives at most $mD$. Comparing with
$m^3/64$ proves both bounds.

Suppose $m\ge D$, and put $L=\log m$. For $g<14$, use $s=4,n=\floor{d/4}$, so
$D/16<m_0\le D$. Each low-density or small-domain piece carries at most
$m^3/D$ paths, and a regular piece carries at most $2m^3/m_0$.
Since $m_0\le D$, the latter bound holds for every piece.
By~\eqref{eq:padded-mass}, $P_0\ge m^3/64$. Hence
$K_S(m)\ge (m^3/64)/(2m^3/m_0)=m_0/128$ independently of the
aggregate budget.

For $g\ge14$ take $s=\floor{g/2}-3$ and $n=\min(d/2,\floor{L/s})$. Here $s\ge4$,
$n\ge2$, and $c^{-2}m_0^{-1/d}/p\ge c^{-2}2^{s/2}>2$. By~\eqref{eq:sparse} the
low-density pieces together carry at most $2^{-g/2}m^3\le pm^3/8$. Each remaining
piece carries at most $2m^3/m_0$, since $mD\le m^3/m_0$ (both $D$ and $m_0$ are
at most $m$). Hence
\[
 K_S(m)\ge pm_0/16,\qquad \log K_S(m)\ge s(n-1)-4.
\]
Indeed $s\ge g/2-4\ge g/5$ for $g\ge14$. Since $L/s\ge2$, rounding $L/s$ down loses at most a factor
of two. Hence $sn\ge\min(dg/10,L/2)$ and $n-1\ge n/2$,
which proves the claimed order.

Finally when $g\ge16$ and $d\le L\le dg/8$, use $s=\max(4,\ceil{2L/d})$ and
$n=\floor{L/s}$. For $k=\floor{g/2}\ge8$ we have $g/4<(k+1)/2\le k-3$. Thus $s\le
k-3$ and $2\le n\le d/2$. The same estimates give $\log K_S(m)\ge
L-2s-4\ge(1-4/d)L-8$.
\end{proof}

In particular, at fixed $\Lambda$, choosing $d=\Theta(\sqrt{\log m})$ forces
$m^{\Omega(1)}$ pieces at every sufficiently large size. If $d/\sqrt{\log
m}\to\infty$ with $d\le\log m$, the lower bound becomes $m^{1-o(1)}$.

\section{Counting the full sparse loops}\label{sec:scan}

Fix a list $\mathcal L$ obtained from $A,B$ before seeing a binary query
matrix $C$ on $X\times Z$. A positive answer seeks a path $(x,y,z)$
with $C(x,z)=1$. Use the full rule and the two sparse loops as printed
in~\cite[Section 6]{full} (\clwsource{1251}{1264}). Define $e_i=\nnz(A_i)$,
$f_i=\nnz(B_i)$ and
\[
 \mathcal I=\{i:f_i>1,\ \min(a_i,b_i)\le\delta\},\qquad
 t_i=\begin{cases}
 x_i f_i & f_i\le1,\\
 \min(z_i e_i,x_i f_i)& i\in\mathcal I,\\
 0 & \text{otherwise}.
 \end{cases}
\]
The right single-edge test has priority, even when the left side is empty. For
$i\in\mathcal I$, comparing the densities picks the shorter scan, with equal
lengths in a tie. Thus, with $K=|\mathcal L|$,
\[
 P_{\mathcal I}:=\sum_{i\in\mathcal I}P_i
 \le S:=\sum_{i\in\mathcal I}\min(a_i,b_i)V_i,\qquad
 T:=\sum_i t_i=S+\sum_{i:f_i=1}x_i\le S+mK.
\]
Let $W(\mathcal L,C)$ count entries to the two sparse loop bodies. An early
return only shortens the scan. For $C=0$ all candidate tests fail and the regular
density test cannot succeed. Hence
\[
 0\le W(\mathcal L,C)\le T=W(\mathcal L,0)=\max_C W(\mathcal L,C).
\]
The order $d$ here is fixed externally. We study the two loop bodies for a
supplied list, without forcing the size-dependent parameter selection or the
decomposition routine of the full algorithm. The equality uses the printed loops
with no preliminary shortcut for $C=0$. The condensed version
\cite[p.~22]{clw} can also scan $C$ and uses a threshold of
$2^{-\eps d/2}$ in its own notation. We analyze only the two loops
specified above.

For three examples take $m=D$ and one full-domain piece.
If $A=J$ and $B$ has one edge, then $S=0$ and $T=m$.
For $A=J$ and $B=I_m$ we have $T=m^2$ but $W(\mathcal L,J)=1$.
Finally, take $A(x,y)=\one[y=1]$ and $B(y,z)=\one[y=m]$.
The two stars use distinct middle vertices, so $AB=0$. Each has
$m$ edges. The scan therefore visits $m^2$ candidates for every query.
These counts exclude support preparation, list construction and
processing of regular pieces.

Replace~\eqref{eq:budget} by a scan constraint. For each path requirement define
\[
 K_T(m,d,\sigma)=\max_{A,B}\min_{\mathcal L}
 \{|\mathcal L|:\ \mathcal L\text{ admissible with that requirement},
 \ \max_C W(\mathcal L,C)\le\sigma m^3\},
\]
with infeasible minimum $+\infty$. The order of choices is input,
list, then query. Mass alone does not ensure correct triangle detection.

\begin{theorem}[Sparse scan budget]\label{thm:scan}
For fixed grid order $d$, the two specified loops, every $m$ and each path requirement,
$\max_{A,B}\min_{\mathcal L}T=m^2$.
Thus $K_T$ is finite exactly when $\sigma m\ge1$. In that case, for $128\,2^{-d/2}\le\sigma\le1$,
\[
 \log(1+K_T)=\Theta\left(1+\min\{\log m,\ d(1+\log(1/\sigma))\}\right).
\]
The same order holds throughout this interval without the feasibility condition
if the budget is imposed only on $S$ or only on $P_{\mathcal I}$.
\end{theorem}
\begin{proof}
For the minimax identity, impose no scan budget in the inner
minimization. For $A=J,B=I_m$, the matching argument of Section~\ref{sec:fixed}
forces a positive regular right side to have $z=1$, hence at most one edge.
If $f_i\le1$, each right edge extends to at most $x_i$ paths.
If $f_i>1$, the full rule therefore forces $i\in\mathcal I$, so
$P_i\le\min(z_i e_i,x_i f_i)$. Thus $P_i\le t_i$ for every piece,
including those with $P_i=0$. Even mass alone gives
\[
 T=\sum_i t_i\ \ge\ \sum_i P_i\ \ge\ P_0=m^2 .
\]
Conversely the middle-vertex partition has at most $m$ pieces and $S=0$. Each
right degree of one contributes at most $m$ visits and larger right degrees
contribute zero. Thus $T\le m^2$ on all inputs.

\emph{Why a count is needed.} On this same input with $m\ge2$, repeat
the piece on $X,\{1\},\{1\}$ with both matrices all ones $m$ times.
Each copy has $P_i=t_i=m$. The list meets the mass target with equality
yet misses $m(m-1)$ original triples. A query supported only at $(1,2)$
has a witness through middle vertex $2$ and finds none in this list.
The lower bound therefore cannot assume that every original path occurs.
The inequality $P_i\le t_i$ above is specific to the matching input.
For $A=B=J$ and $m\ge2$, one full regular piece has $P_i=m^3$ and $t_i=0$.

For the size lower bound it suffices to assume $P_{\mathcal I}\le\sigma m^3$.
Below $D$, use the full-rule lower bounds of Theorem~\ref{thm:fixed}, which used
no aggregate budget in this range. For $m\ge D$ put $g'=2\log(1/\sigma)$. If
$g'<14$, the fixed $q=16$ bound there is likewise independent of the budget.
Otherwise repeat that construction with $s=\floor{g'/2}-3$,
$n=\min(d/2,\floor{(\log m)/s})$. Now $P_{\mathcal I}\le\sigma m^3\le pm^3/8$.
Outside $\mathcal I$, $f_i\le1$ gives $P_i\le m$ and otherwise regularity gives
$P_i\le 2m^3/m_0$. By~\eqref{eq:padded-mass},
\[
 \sum_{i\notin\mathcal I}P_i=\sum_i P_i-P_{\mathcal I}
 \ge P_0-P_{\mathcal I}\ge pm^3/8 .
\]
Division by $2m^3/m_0$ gives the same $pm_0/16$ lower bound.

For the upper bound we reserve half of the scan budget for single
edges. At the lower endpoint this leaves a multiplier of $64$, so
we need the constants in the local estimates.

\paragraph{Extending the construction to multiplier $64$.}
For $64\le\lambda<128$ replace each immediate budget $W$ in
Proposition~\ref{prop:interface} by $W/2$. The residual release
and all child budgets in Appendix~\ref{sec:interface} scale together.
A right increase has no direct output. In the ordinary case direct
output has unchanged cost, so its ratio to the new local budget
doubles. The four charges and the available release satisfy
\[
 \frac{28+7+2+5}{256}=\frac{42}{256}<\frac{64}{256}.
\]
Thus the local inequality still holds. For
$t_0=\ceil{(d-2\log\lambda)_+}$ we have $t_0\le d-12$ and
$t_0+6\le2R\le d-5$, so $R<H$ and $4^{-R}\ge\delta$.
At a stop, $2(1+\sqrt{1+w^2/32})\le w$ holds already for $w\ge64$.
At an expansion use the induction in Lemma~\ref{lem:stop} with
ratio $\lambda/64\ge1$ against the halved budgets.
Lemma~\ref{lem:clip} and the chain count are unchanged.

Take $\lambda=\sigma 2^{d/2}/2\ge64$. The resulting path list has
\[
 \log(1+K)=O(d(1+\log(1/\sigma))),\qquad
 S\le 2^{-d/2}\cost\le\sigma m^3/2
\]
by~\eqref{eq:sparse}. The bound on $K$ follows since $(d-2\log\lambda)_+=2+2\log(1/\sigma)$.
For $m<D$ the middle-vertex partition suffices whenever feasible. For $m\ge D$
choose the shorter list. If the constructed list wins, $K\le m$ and $\sigma
m\ge128\sqrt D\ge2$, hence $T\le S+mK\le\sigma m^3$. With only $S$ or
$P_{\mathcal I}$ constrained the middle-vertex list is always feasible. This
proves the upper bounds.
\end{proof}

\paragraph{Scope.}
The budget counts candidate visits in the two stated loops.
It excludes construction of the list, preprocessing of the matrices,
and processing of regular pieces. The upper bound is witnessed by a
path partition, even when the minimum is taken over lists that need
only preserve mass.

\section{Further questions}\label{sec:questions}
The logarithm of the optimal piece count is determined up to constant
factors. Even in the one-matrix problem with one sparse remainder,
the lower bound $d^2-O(d)$ leaves open the leading constant in the
exponent. For products, Corollary~\ref{cor:linear} suggests asking how
closely the upper bound can approach $dg$ when $g$ tends to infinity.

A different question concerns representations that can merge repeated
terms or select only one witness per positive entry. The incidence
examples permit both shortcuts. A lower bound for either variant would
require control over which output entries each piece covers, beyond
the total mass argument used here. We do not obtain a time lower bound
for Boolean matrix multiplication or a resolution of the algorithmic
question in~\cite[Section 7, Problem 2]{full}.

\appendix
\section{Local guarantees in the full CLW recursion}\label{sec:interface}
We justify Proposition~\ref{prop:interface}. We use the full version
of \clw~\cite{full} at a fixed revision. The source links below point
to that revision. We take the rectangle search, the cube search and
their structural guarantees from that work. We spell out how they imply
the inequalities for an arbitrary prefix of a residual chain, since
we replace some calls before their original stopping time.

\subsection{One expansion and its partition}
Use the notation of Section~\ref{sec:upper} and write $\gamma=1/2048$.
A call with $a,b>\delta$ and $h<H$ selects a right rectangle
$Y^*\times Z^*$ of density $b^*\ge b$. Let $y^*=|Y^*|$, $z^*=|Z^*|$.
The residual child zeros this rectangle in $B$ and keeps the domains,
$A,\alpha,h$ unchanged. It removes a positive number of edges.
The selected rectangle is handled as follows
(\cite[Sections 5.2--5.3]{full}, \clwsource{1010}{1038} and
\clwsource{1062}{1075}).

\paragraph{Right density increase.}
Here $b^*/b\ge16$. The single other child uses
$X,Y^*,Z^*$, the restricted matrices, the same $\alpha$, and increment
\[
 \Delta_B=\min\{H-h,\max(1,\floor{\tfrac34\log(b^*/b)-2})\}.
\]
The cube scale $s$ satisfies $b^*\ge2^s b$, giving both the right scale
constraint and~\eqref{eq:jump}.

\paragraph{Ordinary extraction.}
The selected left matrix $A[X,Y^*]$ is decomposed into edge-disjoint
matrices $A_\ell$ of densities $\mu_\ell$ on rectangles
$X_\ell\times Y_\ell$. Write $a_\ell^{\rm area}=|X_\ell||Y_\ell|$.
The final remainder has the full left domain. Each $\ell$ has a set
$Z_\ell\subseteq Z^*$ for direct output. On
$T_\ell=Z^*\setminus Z_\ell$ the algorithm partitions $Y_\ell$ into
at most $d$ degree buckets and recurses for each nonempty bucket,
provided $T_\ell\ne\emptyset$. Its increment is
\[
 \Delta_\ell=
 \min\{H-h,\max(1,\floor{\tfrac34\log(\mu_\ell/\alpha)-11})\}.
\]
The expression is used only when $\mu_\ell>\delta$.
The capped two-dimensional decomposition and the cube guarantee
give the following alternatives
(\clwsource{879}{891} and \clwsource{1030}{1038}).
\begin{itemize}
\setlength{\itemsep}{2pt}
\item A regular left rectangle has $\mu_\ell<2^{16}\alpha$.
Its complement satisfies $|T_\ell|<\gamma z^*$ and has right density
at most $2b^*$ if nonempty. For a nonempty complement the
increment is one.
\item A left density increase at scale $s$ has
$\mu_\ell\ge\max(2^{16},2^{s-32})\alpha$,
$T_\ell=Z^*$ and right density at most $2b^*$.
This gives $2^s\alpha\le2^{32}$ and~\eqref{eq:jump}, since
$11+3\cdot32/4=35$.
\item The final remainder is output directly when $\mu_\ell\le\delta$.
Otherwise $T_\ell=Z^*$ and $\delta<\mu_\ell\le2^{-32}\alpha$,
so the increment is one.
\end{itemize}
For the final remainder the direct set is all of $Z^*$ when
$\mu_\ell\le\delta$ and empty otherwise (\clwsource{997}{997}).
For any nonempty direct output let $b_\ell$ be its right density.
We have $b_\ell\le3b^*$. If $b_\ell\le\delta$ or $\mu_\ell\le\delta$
use the low-density alternative. Otherwise the direct-output guarantee
gives regularity and minimum degree on the left and on the transpose of
the right (\clwsource{1034}{1038}). A bound $b_\ell>\delta/2$ alone
would not justify this second case.

Each path is assigned first by whether its right edge lies in the
selected rectangle. In an ordinary extraction its left edge selects a
unique $\ell$, its endpoint selects $Z_\ell$ or $T_\ell$, and in the
latter case its middle vertex determines the bucket. The restricted
right child preserves the left column bound. Within bucket $j$ the new
parameter is $2^j\mu_\ell$ and the normalized column degrees are at
most twice this value, by~\cite[Section 5.1]{full}. This establishes
the structural assertions independently of how the subproblems end.

\subsection{Why the immediate budgets fit}
Set $\lambda_h=128\cdot2^h$, $\nu=y^*z^*/(yz)$ and
$W^*=\lambda_h(\alpha b^*)^{1/4}xy^*z^*$.
Since $\nu b^*/b\le1$, concavity applied to the residual density
$b-\nu b^*$ gives
\begin{equation}\label{eq:release}
 W_{\rm res}\le W-\tfrac14(b^*/b)^{3/4}W^*.
\end{equation}
For a right increase, $2^{\Delta_B}\le(b^*/b)^{3/4}/4$, so the
other child's budget fits the subtracted term.

In the ordinary case let $b'_\ell=\den(B[Y_\ell,T_\ell])$ whenever
$T_\ell$ is nonempty. Write $Y_{\ell j}$ for its nonempty degree buckets,
and $b_{\ell j}=\den(B[Y_{\ell j},T_\ell])$. Here $\mu_\ell>\delta$ whenever a child is created. All
nonfinal rectangles are selected without lowering density while the
residual exceeds the threshold, and the final case was treated above.
By the definition of the child parameter, before any recursion,
\[
 \sum_j W_{\ell j}
 =\lambda_h 2^{\Delta_\ell}|X_\ell||T_\ell|
 \sum_j (2^j\mu_\ell b_{\ell j})^{1/4}|Y_{\ell j}|.
\]
Here is the column-bucketing estimate of \clw{}
(\clwsource{954}{972}) in the notation of this sum.
Let $p_j=|Y_{\ell j}|/|Y_\ell|$. Bucket zero contains columns
of normalized degree at most $2\mu_\ell$. For $j\ge1$ the degree
lies in $(2^j\mu_\ell,2^{j+1}\mu_\ell]$. Thus $p_j\le2^{-j}$
by the mean left degree, and $p_j b_{\ell j}\le b'_\ell$ by
counting right edges. Consequently
\[
 \sum_j p_j(2^j b_{\ell j})^{1/4}
 \le (b'_\ell)^{1/4}\sum_j 2^{j/4}p_j^{3/4}
 \le (b'_\ell)^{1/4}\sum_{j\ge0}2^{-j/2}
 \le \tfrac72 (b'_\ell)^{1/4}.
\]
This bounds the sum of immediate budgets by
\begin{equation}\label{eq:bucket}
 \tfrac72\lambda_h 2^{\Delta_\ell}
     (\mu_\ell b'_\ell)^{1/4} a_\ell^{\rm area}|T_\ell|.
\end{equation}
This already sums over the buckets. The two-dimensional telescoping
inequality (\clwsource{907}{921}) and edge conservation give
\begin{equation}\label{eq:tel}
 \sum_\ell \mu_\ell^{1/4} a_\ell^{\rm area}
 \le4(2\alpha)^{1/4}xy^*,\qquad
 \sum_\ell \mu_\ell a_\ell^{\rm area}\le2\alpha xy^* .
\end{equation}
For completeness, let $r$ and $r'$ denote consecutive residual
densities measured on the original left domain of area $xy^*$.
An extracted rectangle of density $\mu_\ell\ge r$ accounts for
$\mu_\ell a_\ell^{\rm area}=(r-r')xy^*$. Thus its normalized
contribution to the first sum is
\[
  (r-r')\mu_\ell^{-3/4}
  \le \int_{r'}^r u^{-3/4}\,du=4(r^{1/4}-(r')^{1/4}).
\]
The final remainder uses the whole domain, with $\mu_\ell=r$
and $r'=0$. A zero remainder contributes nothing.
Telescoping proves the first bound, and summing the removed edge
counts proves the second.
The left density bound on $X\times Y^*$ follows from the column
condition. The four nonresidual charges in units of $W^*$ are
\begin{center}
\begin{tabular}{@{}lll@{}}
\toprule
Contribution & Estimate & Upper bound\\
\midrule
Direct output & $4\cdot6^{1/4}/128$ & $14/256$\\
Final remainder, if recursed on & $7(2^{-32})^{1/4}$ & $7/256$\\
Left increases & $7\cdot2^{1/4}2^{-11}$ & $2/256$\\
Regular complements & $28\sqrt{2}\,\gamma$ & $5/256$\\
\bottomrule
\end{tabular}
\end{center}
For the first row use the first inequality in~\eqref{eq:tel} and the
direct right density bound. For the second use~\eqref{eq:bucket} with
$b'_\ell=b^*$. For the third, $\mu_\ell/\alpha\ge2^{16}$ ensures
$2^{\Delta_\ell}\mu_\ell^{1/4}\le 2^{-11}\alpha^{-3/4}\mu_\ell$.
Use the second inequality in~\eqref{eq:tel}. The last row uses the
first inequality in~\eqref{eq:tel} together with
$|T_\ell|<\gamma z^*$ and $\Delta_\ell=1$.
The sum is at most $28/256$, whereas~\eqref{eq:release} releases
at least $64/256$. This is the local calculation underlying
\cite[Section 5.4]{full} (\clwsource{1128}{1170}), with child budgets
left explicit. It proves~\eqref{eq:local}.

\subsection{Counting an arbitrary prefix}
Let $C,M_0\ge1$ be upper bounds for the constants called
$M_{\rm cube},M_{\rm rect}$ in~\cite[Sections 4.3 and 5.2]{full}.
Both can be chosen to be $2^{O(d)}$ at fixed $\eps$.
On a fixed residual chain, an extraction of cube scale $s$ has relative
right area at least $C^{-1}2^{-sd}$ and density greater than
$2^{-d}$. The decrease in right density over the unchanged domain
is at least $2^{-d}C^{-1}2^{-sd}$. Thus every prefix has at most
$2^d C2^{sd}$ extractions of that scale. Ordinary extractions have
cube scale at most four, so there are at most $N_0=5\cdot2^{5d}C$ of them.

Each ordinary extraction has at most $U_0=48\cdot2^{48d}M_0$ regular
rectangles and one final remainder. It also has at most
$2^d M_0 2^{sd}$ rectangles of a given left scale $s$. Consequently,
direct outputs number at most $N_0(U_0+1)$, ordinary children at most
$dN_0(U_0+1)$, and left-increase children at scale $s$ at most
$dN_0\,2^d M_0 2^{sd}$. The right-increase count is bounded by the
number of extractions of that cube scale. We can take, for example,
$Q=2^{60d}CM_0$. This is the prefix form of the count in
\cite[Section 5.5]{full} (\clwsource{1179}{1200}).
It counts the two contributions of a regular rectangle separately if
both its direct region and its complement are nonempty. The replacement
at the end of a chain is accounted for in Section~\ref{sec:upper}.

\clearpage
\section{Disclosure of AI-Assisted Research Tools}\label{app:disclosure}

AI tools were used at various stages of this research. Their use extended beyond language editing and included exploratory mathematical reasoning, candidate proof development and revision, counterexample construction, algorithmic and complexity analysis, code and test generation, cross-checking of mathematical arguments, and manuscript preparation.

The research involved an iterative process in which AI-generated suggestions, arguments, and computational materials were examined, evaluated, and revised before being incorporated into the work. Because these tools were used across overlapping stages of the investigation, their individual contributions are not meaningfully separable into fixed percentages.

The human author retains responsibility for the final research claims, mathematical content, and integrity of the submitted manuscript. AI systems are acknowledged as research-assistance tools and are not listed as authors.

\end{document}